\documentclass[11pt,letterpaper]{article}
\usepackage[T1]{fontenc}
\usepackage{lmodern}
\usepackage[margin=1.2in]{geometry}
\usepackage{amsmath,amssymb,amsthm}
\usepackage{microtype}
\usepackage{tikz}
\usepackage[hidelinks,pdfencoding=auto]{hyperref}
\hypersetup{
  pdftitle={Exponential Lower Bounds for AC0[p]-Frege on Tseitin Formulas},
  pdfauthor={Mingkun Xiao},
  pdfkeywords={proof complexity, bounded-depth Frege, modular counting, Tseitin formulas}
}
\newtheorem{theorem}{Theorem}[section]
\newtheorem{lemma}[theorem]{Lemma}
\newtheorem{prop}[theorem]{Proposition}
\theoremstyle{definition}
\newtheorem{definition}[theorem]{Definition}
\numberwithin{equation}{section}
\DeclareMathOperator{\rank}{rank}
\DeclareMathOperator{\supp}{supp}
\DeclareMathOperator{\im}{im}
\DeclareMathOperator{\MOD}{MOD}
\newcommand{\Ac}{\mathsf{AC}^0[p]}
\newcommand{\Fp}{\mathbb F_p}
\newcommand{\Zq}{\mathbb Z/q\mathbb Z}
\newcommand{\const}{\mathbf 1}
\newcommand{\edg}{\mathcal E}
\newcommand{\vtx}{\mathcal V}
\newcommand{\charge}{\beta}
\newcommand{\subsec}[1]{\par\smallskip\noindent\textit{#1}\enspace}
\newcommand{\arxivref}[1]{\href{https://arxiv.org/abs/#1}{arXiv:#1}}
\newcommand{\doi}[2]{\href{https://doi.org/#1}{#2}}
\newcommand*{\proofrepo}{https://github.com/CAIMEOX/AC0P-Frege}

\title{Exponential Lower Bounds for $\Ac$-Frege\\on Tseitin Formulas}
\author{Mingkun Xiao\\[2pt]\small\href{mailto:1230604016@cnu.edu.cn}{\texttt{1230604016@cnu.edu.cn}}}
\date{}
\begin{document}
\maketitle

\begin{abstract}
For every prime $p$, we give an explicit family of unsatisfiable CNFs of
width at most three for which depth-$d$ $\Ac$-Frege refutations require
size $\exp(\Omega_{p,d}(N^{1/(200d)}))$ for each fixed $d\ge1$, where
$N$ is the number of variables. The formulas express flow constraints
modulo a prime $q\in\{2,3\}$ distinct from $p$ on graphs of maximum
degree three. The same family works at every depth.

We represent variables by linear operators in characteristic $p$.
Short products obey the Boolean identities on a subspace of at least half
the ambient dimension. A subspace of minimum relative growth controls
the ranks of the approximation errors at all disjunctions in a proof.
To construct the operators, we recover vertex potentials from edge labels
using a Hermitian matrix. We choose a line by maximizing a quadratic
form against adversarial coordinate deletions. This choice is stable under
arbitrary changes to a small set of rows and columns. A Lean~4 formalization proves the size bound
for the unit-charge family.
\end{abstract}

\section{Introduction}\label{sec:intro}

A flow on a graph contributes opposite amounts at the two ends of each
edge. Prescribing a net outflow of one at a single vertex and zero
elsewhere therefore gives an inconsistent system. How hard is it to
refute this system when the flow takes values modulo $q$ and a proof
can count modulo a different prime $p$?

The distinction between the two moduli is central to the circuit lower
bounds of Razborov and Smolensky~\cite{raz,smol}. For proofs there is
a further difficulty. A low-degree polynomial may approximate the truth
value of a formula on most Boolean inputs, but there is no Boolean input
on which all the initial clauses hold. We will instead evaluate
polynomials on a vector space where the clauses hold on many starting
vectors. One of these vectors will also make every inference in a short
proof valid.

\begin{theorem}\label{thm:main}
Fix a prime $p$ and take $q\in\{2,3\}$ with $q\ne p$.
The formulas $F_{b,q}$ of Section~\ref{sec:graph} are explicit unsatisfiable
CNFs of width at most three with $N=3qb(b-1)/2$ variables and $O(N)$ clauses.
There is a constant $C_p$ such that for all sufficiently large $b$
and every integer $d\ge1$, each $\Ac$-Frege refutation of $F_{b,q}$
of depth at most $d$ and size $S$ satisfies
\begin{equation}\label{eq:main}
                   (C_p\log(S+2))^d \ge b^{1/100}.
\end{equation}
Here the rules are those of Section~\ref{sec:syntax} and size counts
all nodes of the written formulas.
\end{theorem}

For each fixed $d$ the bound is $S\ge\exp(\Omega_{p,d}(N^{1/(200d)}))$.
For polynomial size $S\le N^k$, the same inequality gives
$d=\Omega_{p,k}(\log N/\log\log N)$. The choice of $q$ is independent
of the depth. For example, one can take $q=3$ when
$p=2$ and $q=2$ for every odd prime $p$.

\paragraph{Background.}
The instances are bounded-degree variants of Tseitin's graph
contradictions~\cite{tseitin}. Buss, Grigoriev, Impagliazzo and
Pitassi~\cite{bgip} proved linear degree lower bounds for modular
Tseitin principles in polynomial calculus over fields of a different
characteristic. Approximation methods for bounded-depth Frege go back
to Bellantoni, Pitassi and Urquhart~\cite{bpu}. Buss et al.~\cite{bik}
studied the connection between modular Frege and algebraic refutations.
Kraj\'{\i}\v{c}ek~\cite{kraj} gave a reduction to a computational problem
about low-degree polynomials.

Braun~\cite{braun} used a single polynomial multiplier to remove errors
throughout a resolution proof over parities. Pang~\cite{pang} measured
approximation errors by ranks of multiplication maps modulo
bounded-degree consequences. His Proposition~8.2 gives a conditional lower bound for
$\Ac$-Frege in terms of the degree required in polynomial calculus.
Conneryd~\cite{conneryd} used this result to prove depth-two lower
bounds for random CNFs of growing width. Alekseev et al.~\cite{semantic}
proved lower bounds for semantic $\mathsf{AC}^0[2]$-Frege when the input
formulas can be as deep as the proof lines. The syntactic rules
matter for the CNFs here. With unrestricted sound semantic inferences,
one could conjoin the input clauses and infer a contradiction.

\paragraph{Proof outline.}
In Pang's approach the cost of each approximation depends on the growth
of spaces of low-degree polynomials. Iterating the approximation through
many layers makes this dependence important. We retain the rank measure
and change the space on which multiplication acts.
We seek operators on a space $V$ that behave like Boolean variables
in products of length at most $L=\lfloor b^{1/100}\rfloor$ on a
subspace $U$ of dimension at least $\dim V/2$. Every polynomial
expressing a clause violation must vanish on $U$.
The operators can move a vector out of $U$ after just one step.
In Section~\ref{sec:rank} we choose $W\subseteq U$ with minimal relative
growth under short products. Since $U$ already occupies half the space,
the growth factor is at most two. The resulting rank comparison works
at every layer with the same $W$.

Section~\ref{sec:local} constructs the operators from a function assigning
vertex potentials to edge labels. The function must respect changes by
gradients everywhere. For a $1-o(1)$ fraction of starting labelings it
must also be stable
under \emph{all} changes to at most $L$ edges. Section~\ref{sec:geometry}
obtains both properties by rounding a complex line selected from a random
matrix. Randomness enters only in the proof of existence of this function.
Section~\ref{sec:formal} describes the formalized theorem.

\section{Tseitin formulas and modular Frege}\label{sec:graph}

\subsection{The graph and its clauses}
Let $b\ge4$ and write $[b]=\{1,\ldots,b\}$. Call the vertices of
the complete graph on $[b]$ \emph{centers}. Replace center $i$ by a path
\[
               (i,1)\longrightarrow (i,2)\longrightarrow
               \cdots\longrightarrow (i,b).
\]
For $i<j$ add the \emph{cross edge} $(i,j)\to(j,i)$. This gives a
connected graph $G_b=(\vtx,\edg)$ of maximum degree three with $n=b^2$
vertices and $m=3b(b-1)/2$ edges.

Let $B$ be the incidence matrix of $G_b$, with $+1$ at the tail of each edge
and $-1$ at the head. We use this convention for both flows $Bf$ and
gradients $(B^\top g)_e=g_{\rm tail}-g_{\rm head}$.

Fix a charge $\charge\in(\Zq)^\vtx$ of total sum one.
For definiteness let $\charge$ be the unit charge at $(1,1)$.
The proof works for every such charge. The variable $x_{e,a}$ represents
the assertion that edge $e$ carries flow $a\in\Zq$.
The formula $F_{b,q}$ encodes $Bf=\charge$ by two kinds of clauses.
\begin{enumerate}
\item For each edge $e$, include $\bigvee_a x_{e,a}$ and all
$\neg x_{e,a}\lor\neg x_{e,a'}$ for $a\ne a'$.
\item For each vertex $v$ and each tuple $(a_e)_{e\ni v}$ with
$\sum_{e\ni v}B_{v,e}a_e\ne\charge_v$, include
$\bigvee_{e\ni v}\neg x_{e,a_e}$.
\end{enumerate}
Every variable occurs. There are $N=qm$ variables and at most
$m(1+\binom q2)+nq^3$ clauses, each of width at most three.
A satisfying assignment would select one flow per edge. Summing the
vertex equations would give $0=1$ in $\Zq$.

\begin{figure}[tb]
\centering
\begin{tikzpicture}[font=\small,line cap=round]
\begin{scope}[x=1.22cm,y=-.78cm]
  \foreach \i in {1,...,4}{
    \node at (.57,\i) {$\i$};
    \node at (\i,.48) {$\i$};
    \draw[line width=.6pt] (1,\i)--(4,\i);
  }
  \node at (.57,.48) {$i\backslash j$};
  \draw[line width=1.8pt] (1,2)--(2,2);
  \foreach \i/\j/\bend in {1/2/0,1/3/.39,1/4/.43,2/3/0,2/4/.39,3/4/0}{
    \pgfmathsetmacro{\mid}{(\i+\j)/2}
    \draw[preaction={draw=white,line width=2.9pt},line width=.55pt,
      dash pattern=on 2.5pt off 1.5pt] (\j,\i)
      .. controls ({\mid+\bend},\mid) and ({\mid+\bend},\mid) .. (\i,\j);
  }
  \foreach \i in {1,...,4} \foreach \j in {1,...,4}
    \draw[fill=white,line width=.6pt] (\j,\i) circle[radius=2.7pt];
  \fill (1,1) circle[radius=2.7pt];
  \foreach \j in {2,3,4} \draw[fill=black!28,line width=.6pt]
    (\j,2) circle[radius=2.7pt];
\end{scope}
\begin{scope}[shift={(6.55,0)},x=.78cm,y=-.78cm]
  \fill[black!10] (1.5,.5) rectangle (2.5,4.5);
  \fill[black!10] (.5,1.5) rectangle (4.5,2.5);
  \foreach \i in {1,...,4}{
    \node at (\i,.03) {$\i$};
    \node at (.03,\i) {$\i$};
    \foreach \j in {1,...,4} {
      \ifnum\i=2 \ifnum\j>2 \node at (\j,\i) {$\times$};
        \else \node at (\j,\i) {$\cdot$};\fi
      \else\ifnum\j=2 \ifnum\i>2 \node at (\j,\i) {$\times$};
        \else \node at (\j,\i) {$\cdot$};\fi
      \else \node at (\j,\i) {$\cdot$};
      \fi\fi
    }
  }
  \draw (.72,.5)--(.5,.5)--(.5,4.5)--(.72,4.5);
  \draw (4.28,.5)--(4.5,.5)--(4.5,4.5)--(4.28,4.5);
\end{scope}
\end{tikzpicture}
\caption{The graph $G_4$ and one change of label. The black vertex
carries the charge. Dashed edges join transposed pairs. Changing the
label on the bold path edge changes the integrated potentials at the
three shaded vertices to its right. Only cross edges to paths 3 and 4
can then change their residual labels. The crosses mark the affected
entries of the matrix in Section~\ref{sec:geometry}.}
\label{fig:graph}
\end{figure}
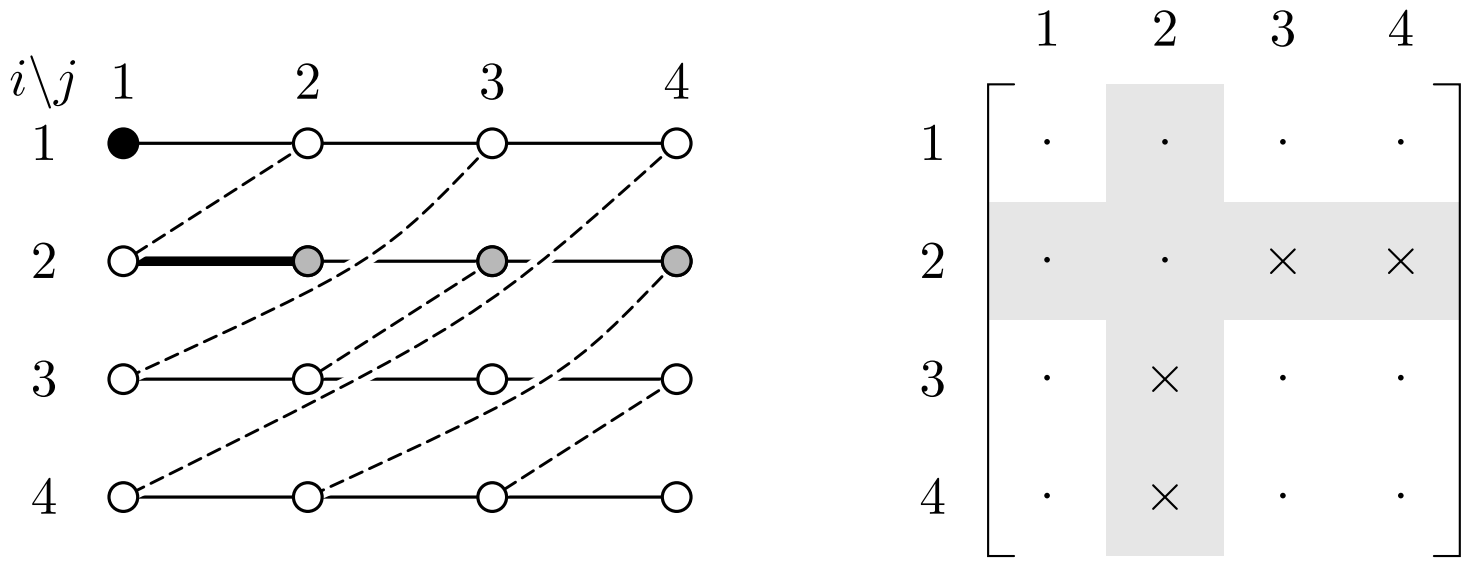

\subsection{The proof system}\label{sec:syntax}
We use the unbounded-disjunction calculus of
Pang~\cite[Definition~8.1]{pang}, following~\cite{bpu,bik}.
A formula is a tree with variable leaves, negations, disjunctions
and modular tests $\MOD_{p,j}$ for $j\in\Fp$. A modular test is true
when the number of true inputs is $j$ modulo $p$. Disjunctions take
sets of children and modular gates take multisets. In particular,
contraction is allowed only for disjunctions. A singleton disjunction
may be identified with its child. We write $\bot=\bigvee\varnothing$
and use the De Morgan definition of conjunction.

A refutation is a list of lines ending in $\bot$. An initial clause
may be written at any step, and a line may be cited repeatedly.
Fresh Boolean variables are allowed. Depth counts disjunctions and
modular tests on a root-to-leaf path, maximized over all paths in all lines.
Negations add no depth. Size is the sum of the tree node counts of all
written lines, including leaves. Excluded middle $A\lor\neg A$ is an axiom.
The rules of weakening, cut and merging are
\begin{gather*}
 \frac{A}{A\lor B}
 \qquad \frac{\bigvee\Gamma}{\bigvee(\Gamma\cup\Delta)}
 \qquad
 \frac{\bigvee(\Gamma\cup\{A\})\quad\bigvee(\Delta\cup\{\neg A\})}
      {\bigvee(\Gamma\cup\Delta)},\\[3pt]
 \bigvee\bigl(\{\bigvee\Gamma\}\cup\Delta\bigr)
                 \quad\longleftrightarrow\quad \bigvee(\Gamma\cup\Delta).
\end{gather*}
The double arrow denotes two rules on whole lines. Reassociation
inside an arbitrary context is not a syntactic identification.

The empty modular tests have axioms $\MOD_{p,0}()$ and
$\neg\MOD_{p,j}()$ for $j\ne0$. For a multiset $\mathcal A$ and a
formula $B$, write
\[
 X=\MOD_{p,j}(\mathcal A),\qquad Y=\MOD_{p,j}(\mathcal A,B),\qquad
 Z=\MOD_{p,j-1}(\mathcal A).
\]
The recurrence axiom is
\begin{equation}\label{eq:mod}
        Y\ \leftrightarrow\ ((X\land\neg B)\lor(Z\land B)).
\end{equation}
Here $P\leftrightarrow Q$ abbreviates
$(\neg P\lor Q)\land(P\lor\neg Q)$. A proof may also use
any of the four clauses
\begin{equation}\label{eq:four}
\begin{gathered}
 B\lor X\lor\neg Y,\qquad B\lor\neg X\lor Y,\\
 \neg B\lor\neg Y\lor Z,\qquad \neg B\lor Y\lor\neg Z .
\end{gathered}
\end{equation}

\section{From local evaluation to a size lower bound}\label{sec:rank}

For a clause $C$, let $f_C$ be its \emph{violation polynomial}.
It is the product of $1-x_i$ for positive literals and $x_i$ for negative
literals. On Boolean inputs it vanishes precisely when $C$ holds.

\begin{definition}\label{def:local}
Let $F$ be a CNF on $N$ variables, and let $V$ be a nonzero
finite-dimensional space over a field $K$ of characteristic $p$. A \emph{local evaluation through degree $D$} of $F$
consists of linear maps $T_i\colon V\to V$, one for each variable,
and a subspace $U\le V$ with the following properties.
\begin{enumerate}
\item For $u\in U$, the value of $T_{i_s}\cdots T_{i_1}u$ for $s\le D$
depends only on the set $\{i_1,\ldots,i_s\}$.
\item For every clause $C$ of $F$, we have $\deg f_C\le D$ and
$f_C(T)u=0$ for all $u\in U$.
\end{enumerate}
\end{definition}

To evaluate a polynomial at $T$, fix an order for the factors of each
monomial. On $U$, all orders give the same answer through degree $D$.
More generally, any two polynomials of degree at most $D$ that agree on
the Boolean cube give the same operator on $U$. Indeed, they have the
same multilinear reduction by uniqueness of multilinear interpolation.
This also applies to ordered products of polynomial operators when the
sum of the degrees is at most $D$.

\begin{prop}[Size versus degree]\label{prop:transfer}
Suppose a CNF of width at most three has a local evaluation through
degree $D$ with $\dim U\ge\dim V/2$. If it has a refutation of depth
at most $d\ge1$ and size $S$ in the system of Section~\ref{sec:syntax}, then
\[
          D < 100(p+1)\big((p-1)\lceil4\log(4S+4)\rceil\big)^d .
\]
Here and below $\log$ is the natural logarithm.
\end{prop}

We prove this proposition first. Its hypothesis will be verified for
$F_{b,q}$ with $D=L$ in Sections~\ref{sec:local} and~\ref{sec:geometry}.
The main difficulty is that $T_i u$ need not lie in $U$. We must control the
effect of applying one polynomial before another.

\subsection{One subspace for all errors}
Fix an integer $1\le a\le D$. Let $\mathcal M$ be the set of words
of length at most $a$ in the $T_i$, including the identity. Write
$\mathcal M Y$ for the span of their images of a subspace $Y$.
Following the minimum-growth argument of Petridis~\cite{petridis},
choose a nonzero $W\le U$ minimizing
\[
          r=\frac{\dim\mathcal M W}{\dim W},
          \qquad Z=\mathcal M W .
\]
Testing $U$ shows that $1\le r\le2$. Boolean evaluation holds on $Z$
through degree $D-a$, since a word of length at most $a$ can be
appended on the right when evaluating on $W$.

\begin{lemma}[Rank comparison]\label{lem:least}
For every map $F\colon V\to V^s$ whose components are polynomial
operators of degree at most $D-a$,
\[
                  \rank(F|_Z)\le r\,\rank(F|_W).
\]
\end{lemma}
\begin{proof}
Put $Y=\ker(F|_W)$. For $y\in Y$ and $M\in\mathcal M$, moving $M$
to the left in each component of $FMy$ shows that $FMy=0$.
Thus $\mathcal M Y\subseteq\ker(F|_Z)$. By minimality,
$\dim\mathcal M Y\ge r\dim Y$, including when $Y=0$.
Subtract from $\dim Z=r\dim W$.
\end{proof}

\subsection{Reducing the error at a disjunction}

Suppose $g_1,\ldots,g_s\in\Fp[x_1,\ldots,x_N]$ are Boolean-valued
on the Boolean cube and have degree at most $a$. Set $G_i=g_i(T)$.
We want a polynomial $P$ indicating that all the $g_i$ vanish.
A false positive is witnessed by some nonzero $Pg_i$. We measure
all these errors together by the rank of a single map,
\[
 F_Pu=\bigl(P(T)G_i u\bigr)_{i=1}^s,\qquad R(P)=\rank(F_P|_Z).
\]
On a Boolean input where some $g_j=1$, a sum with independent fair
binary coefficients is nonzero with probability at least $1/2$, by
conditioning on all coefficients except the $j$th. We need a sum
that detects at least half the dimension of an error space.

\begin{lemma}[Rank reduction]\label{lem:step}
If $\deg P\le h$ and $h+(p+3)a\le D$, some $Q=\sum_i c_i g_i$ with
$c_i\in\{0,1\}$ satisfies
\begin{equation}\label{eq:gain}
          R\big(P(1-Q^{p-1})\big)\le
                    \left(1-\frac{1}{2r}\right)R(P).
\end{equation}
\end{lemma}
\begin{proof}
On $V^s$ let $G_i$ act componentwise. On the subspace $Y=F_P W$
these operators commute pairwise and are idempotent, by Boolean
evaluation on $W$ through degree $h+3a$. Their common kernel in $Y$
is zero. Indeed, the $i$th component of $G_i F_Pu$ equals the $i$th
component of $F_Pu$ for $u\in W$.

We claim that some sum $M=\sum_i c_iG_i$ has rank at least $\dim Y/2$
on $Y$. Let $Y_1=Y$ and $Y_{j+1}=Y_j\cap\ker G_j$, so $Y_{s+1}=0$.
Choose the coefficients in reverse order. Given $M_0=\sum_{i>j}c_iG_i$,
our two choices $M_0$ and $M_0+G_j$ agree on $Y_{j+1}$. Their common
image there is killed by $G_j$, by commutation on $Y$. On $Y_j$,
applying $G_j$ to the two maps gives maps whose difference is
$G_j^2=G_j$. The sum of their ranks is at least
$\dim Y_j-\dim Y_{j+1}$. Hence one choice $M_1$ satisfies
\[
 \rank(M_1|_{Y_j})\ge \rank(M_0|_{Y_{j+1}})
                  +\tfrac12(\dim Y_j-\dim Y_{j+1}).
\]
Indeed, the first term counts dimensions in $\ker G_j$ and the second
counts dimensions surviving $G_j$. Summing proves the claim without
assuming that any $G_i$ preserves $Y$.

Take $Q$ with these coefficients. We have $Q(T)W\subseteq Z$, and
commuting factors on $W$ gives $F_P Q(T)W=M Y$. Thus
\[
 \dim F_P Q(T)W\ge\tfrac12\rank(F_P|_W)\ge R(P)/(2r)
\]
by Lemma~\ref{lem:least}. Put $P'=P(1-Q^{p-1})$. On $Z$ the new kernel
contains the old one, since the new factor can be moved to the left.
It also contains $Q(T)W$, since $Q-Q^p$ vanishes on the Boolean cube.
Both operations cost at most $h+(p+1)a$ on $W$, including the word
appended in passing to $Z$. The dimension gained modulo the old kernel
is at least $\dim F_P Q(T)W$. This gives~\eqref{eq:gain}.
\end{proof}

\subsection{A common vector for the proof}

Suppose, towards a contradiction, that the refutation in
Proposition~\ref{prop:transfer} exists and
\begin{equation}\label{eq:budget}
 t=\lceil4\log(4S+4)\rceil,\qquad a=((p-1)t)^d,\qquad D\ge100(p+1)a .
\end{equation}
Choose $W,Z$ once for this $a$. Assign a polynomial $B_A$ over $\Fp$
to each distinct subformula $A$, using the same polynomial at every
occurrence. Identify singleton disjunctions with their child before this
assignment. This can only reduce the number and depth of the gates.
Use $x_i$ for an input variable and $0$ for a fresh variable. Set
\[
 B_{\neg A}=1-B_A,\qquad
 B_{\MOD_{p,j}(A_1,\ldots,A_s)}
             =1-\left(\sum_i B_{A_i}-j\right)^{p-1}.
\]
For $A=\bigvee_i A_i$ put $g_i=B_{A_i}$. Starting with $P=1$, use
Lemma~\ref{lem:step} successively $t$ times to obtain
\begin{equation}\label{eq:or}
         B_A=1-P_A,\qquad P_A=\prod_{k=1}^t(1-Q_k^{p-1}),
         \qquad Q_k=\sum_i c_{ki}g_i .
\end{equation}
Use $B_\bot=0$. All these polynomials are Boolean-valued on the cube.
Induction on the tree shows that the degree at depth $j$ is at most
$((p-1)t)^j$. In particular, all intermediate products have degree
at most $a$, so the lemma applies at each step.

For each disjunction the map with components $(1-B_A)B_{A_i}$ on $Z$
has rank at most $(3/4)^t\dim Z$ by~\eqref{eq:gain}. There are at most
$S$ such maps. Since $2S(3/4)^t<1$ and $\dim Z\le2\dim W$, the sum
of their ranks is less than $\dim W$. Choose a nonzero $\xi\in W$ in
all their kernels.

Write $R\simeq R'$ if $R(T)\xi=R'(T)\xi$. Every disjunction satisfies
\begin{equation}\label{eq:logic}
  (1-B_A)B_{A_i}\simeq0\quad\text{for every }i,\qquad
      B_A=\sum_i V_i B_{A_i},\qquad \deg V_i\le a .
\end{equation}
The second identity follows by telescoping $1-P_A$ in~\eqref{eq:or}
and expanding one copy of $Q_k$ in each summand. Both statements also
hold for singleton and empty disjunctions. We can multiply an equality
at $\xi$ by a polynomial as long as the total degree stays within $D$.
First apply the multiplier on the left, then reorder on $\xi\in U$.

\begin{lemma}[Preservation of lines]\label{lem:rules}
With these polynomials and $\xi$, every line $A$ of the refutation
satisfies $B_A\simeq1$.
\end{lemma}

The main point is that~\eqref{eq:logic} works in both directions.
The complement of a disjunction kills each child. Conversely, any
polynomial that kills every child kills the disjunction. For example,
consider a cut on $A$ with conclusion $C=\bigvee(\Gamma\cup\Delta)$.
Set $R=1-B_C$. Then $R(1-B_A)$ kills every child of the first premise
$\bigvee(\Gamma\cup\{A\})$, using $B_A(1-B_A)\simeq0$. If that premise
has value one, $R(1-B_A)\simeq0$. The second premise gives
$RB_A\simeq0$. Adding yields $R\simeq0$, regardless of the number of
disjuncts. Appendix~\ref{sec:rules} gives the other cases and the degree
bounds for this induction.

\begin{proof}[Proof of Proposition~\ref{prop:transfer}]
Under~\eqref{eq:budget}, Lemma~\ref{lem:rules} applied to the final line
would give $0=B_\bot\simeq1$, contrary to $\xi\ne0$.
\end{proof}

\section{Operators from stable vertex potentials}\label{sec:local}

We now construct the local evaluation. Throughout the rest of the proof,
$L=\lfloor b^{1/100}\rfloor$. A labeling $c\in(\Zq)^\edg$ will index
a starting vector. We use the whole space of edge labelings, without
imposing any vertex equations on $c$.

\subsection{The selection problem}
A potential is a vertex function modulo addition of a constant.
Write $\|[g]\|_0$ for the minimum support size among representatives
of $[g]\in(\Zq)^\vtx/\langle\const\rangle$. We seek a function
\[
 s\colon (\Zq)^\edg\longrightarrow(\Zq)^\vtx/\langle\const\rangle
\]
that is \emph{equivariant} under gradients, meaning that for all $c,g$,
\begin{equation}\label{eq:equiv}
                         s(c+B^\top g)=s(c)+[g].
\end{equation}
Call $c$ \emph{good} for $s$ if
\begin{equation}\label{eq:good}
 \|s(c+a)-s(c)\|_0\le n/20
             \qquad\text{for every }a\text{ with }|\supp a|\le L .
\end{equation}

\begin{lemma}[Stable potentials]\label{lem:potential}
For $q=2,3$ there is an equivariant $s$ for which a fraction $1-o(1)$
of all labelings are good as $b\to\infty$.
\end{lemma}

Section~\ref{sec:geometry} proves the lemma. Its quantifiers are crucial.
At every good starting point the same function $s$ handles all
allowed perturbations. This will let us compare different orders of
the same shifts even if some intermediate labelings are bad.

\subsection{Shifts with a scalar factor}
\begin{lemma}\label{lem:large}
Given the function in Lemma~\ref{lem:potential}, for all sufficiently
large $b$ the formula $F_{b,q}$ has a local evaluation through degree
$L$ in characteristic $p$ with $\dim U\ge\dim V/2$.
\end{lemma}
\begin{proof}
Since $p\ne q$, some finite extension $K$ of $\Fp$ contains an element
$\omega$ of order $q$. Let $V$ have basis $v_{[c]}$ over $K$ indexed by
the quotient
\[
               \Omega=(\Zq)^\edg/\im B^\top .
\]
For each potential choose a representative $\nu$ of minimum support,
breaking ties once for each class. Two representatives of support less than $n/2$
agree at some vertex and differ by a constant, so they coincide. We use $e$ also for the unit array at edge $e$.
Define a shift on the basis by
\begin{equation}\label{eq:shift}
 X_e v_{[c]}=\omega^{\charge\cdot\nu(s(c+e)-s(c))}\,v_{[c+e]} .
\end{equation}
By~\eqref{eq:equiv}, both the exponent and goodness are independent
of the representative $c$. Let $U$ be the span of the good classes.
All fibers of the quotient have equal size, so $\dim U\ge\dim V/2$
for large $b$.

Fix a good $c$. Put $d_c(a)=\nu(s(c+a)-s(c))$ for $|\supp a|\le L$.
Whenever $a$ and $a+e$ both satisfy this bound,
\[
         \nu(s(c+a+e)-s(c+a))=d_c(a+e)-d_c(a).
\]
Indeed, the right side represents the required potential and has support
at most $n/10$. Consider a sequence of shifts using at most $L$ distinct
edges, with arbitrary repetitions. Every partial sum has support at
most $L$, so the exponents telescope. For $a=e_1+\cdots+e_k$ we obtain
\begin{equation}\label{eq:path}
      X_{e_k}\cdots X_{e_1}v_{[c]}
             =\omega^{\charge\cdot d_c(a)}v_{[c+a]} .
\end{equation}
Only the starting labeling had to be good. We may therefore reorder
these shifts and reduce their powers modulo $q$.

For a vertex $v$ take $a=B^\top\mathbf 1_v$. Then $[c+a]=[c]$ and
$d_c(a)=\mathbf 1_v$ by equivariance. Hence
\begin{equation}\label{eq:star}
           \prod_{e\ni v}X_e^{B_{v,e}}=\omega^{\charge_v} I
                      \qquad\text{on }U,
\end{equation}
where exponents are represented by integers in $\{0,\ldots,q-1\}$.
These equations explain why the restriction to starting vectors matters.
Multiplying all the equations and cancelling opposite edge powers would
require commutation for a product involving the whole graph.
Equation~\eqref{eq:path} permits this cancellation only for at most $L$
distinct edges.

\subsec{Boolean variables.}
Use the Fourier projections
\begin{equation}\label{eq:indicator}
             T_{e,a}=q^{-1}\sum_{j=0}^{q-1}\omega^{-aj}X_e^j .
\end{equation}
Here $q$ is invertible in $K$. Within a product on $U$ involving
at most $L$ distinct edges,~\eqref{eq:path} permits the usual cyclic
character identities. For each edge the $T_{e,a}$ are orthogonal
idempotents summing to $I$, and $X_eT_{e,a}=\omega^aT_{e,a}$.
These identities give Boolean evaluation and kill all edge-clause
violations.

For a forbidden tuple at $v$, multiply~\eqref{eq:star} on the left
by the product of its indicators and reorder on $U$. This gives
\[
 \left(\omega^{\sum_{e\ni v} B_{v,e}a_e}-\omega^{\charge_v}\right)
             \prod_{e\ni v}T_{e,a_e}=0\qquad\text{on }U .
\]
The scalar is nonzero. The product is the vertex-clause violation,
so the proof is complete.
\end{proof}

\begin{proof}[Proof of Theorem~\ref{thm:main} assuming Lemma~\ref{lem:potential}]
Apply Proposition~\ref{prop:transfer} with $D=L$ using Lemma~\ref{lem:large}.
This gives
\[
 \lfloor b^{1/100}\rfloor
 <100(p+1)\big((p-1)\lceil4\log(4S+4)\rceil\big)^d .
\]
Since $d\ge1$ and $S\ge1$, the constant and rounding losses can be
absorbed into the base of the $d$th power. This proves~\eqref{eq:main}.
\end{proof}

\section{Constructing stable potentials}\label{sec:geometry}

It remains to prove Lemma~\ref{lem:potential}. We first integrate along
the paths of $G_b$. This fixes the potential up to one offset per path.
A Hermitian matrix encodes the remaining data, with a change of offsets
acting by diagonal conjugation. This is the symmetry used in angular
synchronization~\cite{singer}. Here there is no planted vector to
recover. We need a choice of line that changes little even when an
adversary changes entire rows and columns.

\subsection{From paths to a Hermitian matrix}
Integrate $c$ along the path of each center, setting its first vertex potential to
zero. Denote the resulting vertex function by $t(c)$. On path edges it satisfies
$B^\top t=c$. For $i<j$, set
\begin{equation}\label{eq:phasecross}
                 h_{ij}(c)=c_{(i,j)\to(j,i)}-t(c)_{i,j}+t(c)_{j,i}.
\end{equation}
On replacing $c$ by $c+B^\top g$, the path potentials change by $g$ minus the value
$g_i^0$ at the first vertex of each path. Thus $h_{ij}$ changes by $g_i^0-g_j^0$. If
instead we change at most $L$ entries of $c$, only pairs incident to a set of at
most $L$ centers change. For each changed path edge take its center, and for each
changed cross edge take one of its ends.

For example, changing the label of the first edge on path 2 of $G_4$
changes $t$ at $(2,2),(2,3),(2,4)$. Only the last two vertices meet
cross edges, so only $h_{23}$ and $h_{24}$ change
(Figure~\ref{fig:graph}).

Let $\zeta=\exp(2\pi\mathrm i/q)$. Draw a Hermitian $b$ by $b$ matrix $Z$ with
independent entries above the diagonal distributed as $(X+\mathrm i Y)/\sqrt{2b}$,
and diagonal entries distributed as $X/\sqrt b$, all real Gaussians being
independent standard normals. Use this same $Z$ for every $h$. Define
\[
 A(h)_{ij}=Z_{ij}\zeta^{h_{ij}}\quad (i<j),\qquad
 A(h)_{ii}=Z_{ii},\qquad A(h)_{ji}=\overline{A(h)_{ij}} .
\]
For fixed $h$ this is a normalized Gaussian unitary ensemble (GUE) matrix. A change
$h_{ij}\mapsto h_{ij}+r_i-r_j$ conjugates $A$ by
$D_r=\operatorname{diag}(\zeta^{r_i})$. Sparse changes of $c$ preserve a principal
submatrix of size at least $b-L$. These two properties of the encoding will be used
separately.

\subsection{Spectral estimates}\label{sec:line}
For each deterministic $h$, write $\lambda_1\ge\lambda_2\ge\cdots$ for the
eigenvalues of $A=A(h)$. With probability $1-o(1)$,
\begin{equation}\label{eq:gue}
       1\le\lambda_1,\qquad \|A\|_{\rm op}\le4,\qquad
                         \lambda_1-\lambda_2\ge b^{-3/4}.
\end{equation}
Indeed, the eigenvalues of $\sqrt b A$ have joint law (1.1) of Ram\'irez, Rider and
Vir\'ag~\cite{rrv} with parameter $2$. By their Theorem~1.1 and Proposition~3.5,
\[
             b^{2/3}(2-\lambda_1,2-\lambda_2)
                   \ \Longrightarrow\ (\Lambda_0,\Lambda_1),
                   \qquad \Lambda_0<\Lambda_1\ \text{a.s.}
\]
The normalized gap $b^{2/3}(\lambda_1-\lambda_2)$ therefore exceeds $b^{-1/12}$ with
probability tending to one. The same convergence for the largest eigenvalue of $-A$
supplies the other edge of the norm bound. Appendix~\ref{sec:elementary} gives a
direct proof with the slightly weaker gap $b^{-0.77}$, which also suffices.

Let $v$ be a unit top eigenvector. The GUE density is proportional to
$\exp(-b\operatorname{tr}(A^2)/2)$, so the law of its top eigenspace is
unitarily invariant. The spectrum is simple almost surely, since the
discriminant is a nonzero polynomial and the law has a density. Thus the moduli of the coordinates of $v$ have the law of independent
standard complex Gaussian moduli divided by their Euclidean norm. With probability $1-o(1)$ we have
\begin{equation}\label{eq:flat}
  \|v\|_\infty\le b^{-1/2}\log b,\qquad
  \#\{i:|v_i|< b^{-1/2-1/100}\}\le b^{1-1/100}.
\end{equation}
Indeed the squared moduli before normalization are independent mean-one
exponentials. Their sum lies between $b/2$ and $2b$ with high probability.
A union bound gives the maximum estimate. The expected number below
$2b^{-2/100}$ is at most $2b^{1-2/100}$, so Markov's inequality gives the
second bound.

\subsection{Maximizing after deletions}
For $J\subseteq [b]$ write $w_{\bar J}$ for $w$ with the coordinates in $J$ zeroed.
For a Hermitian matrix $A'$ choose a unit vector $w$ maximizing
\begin{equation}\label{eq:robust}
               \min_{J\subseteq[b],\ |J|\le L}
                     w_{\bar J}^{*} A' w_{\bar J}.
\end{equation}
We keep the original scale of $w_{\bar J}$ after deletion. Compactness gives a maximum.
Its value is unchanged by conjugation by a diagonal unitary, with the vector
transformed by that unitary.

\begin{lemma}[Stability under changes of rows and columns]\label{lem:robust}
Suppose $A$ satisfies \eqref{eq:gue} and its top vector satisfies the first part of
\eqref{eq:flat}. Suppose $A'$ agrees with $A$ off the rows and columns in $I$,
$|I|\le L$. Every maximizing vector in \eqref{eq:robust} has a choice of phase for
which
\[
                              \|w-v\|_2\le b^{-1/10}
\]
for all sufficiently large $b$.
\end{lemma}
\begin{proof}
Deleting a set $K$ of at most $2L$ coordinates from $v$ loses at most
$12\|v_K\|_2^2$ in its Rayleigh numerator. Indeed, with $v_K=v-v_{\bar K}$, the
numerator after deletion is
\[
    \lambda_1-2\lambda_1\|v_K\|_2^2+v_K^* A v_K .
\]
Set $E_0=24L(\log b)^2/b$. The unit vector obtained by normalizing $v_{\bar I}$ has
value at least $\lambda_1-E_0$ in~\eqref{eq:robust}. Every further deletion $J$ uses
the old matrix and deletes $I\cup J$ in total. The numerator is positive and the
normalization can only increase it.

For a maximizer $w$ we may now take $J=I$ in the minimum. With $x=w_{\bar I}$ we obtain
\[
          \lambda_1-E_0\le x^* A x
           \le \lambda_1\|x\|_2^2
              -(\lambda_1-\lambda_2)(\|x\|_2^2-|v^*x|^2).
\]
Thus $\|w_I\|_2^2\le E_0$ and $1-|v^*x|^2\le E_0(1+b^{3/4})$. Aligning the phase of
$x$ with $v$ gives
$\|x-v\|_2^2\le2(1-|v^*x|^2)$. Now add back $w_I$ and use the triangle inequality.
The claim follows since $E_0 b^{3/4}=O(b^{-0.24}(\log b)^2)$. No norm or gap
assumption on $A'$ was used.
\end{proof}

\paragraph{Choosing the lines equivariantly.}
The spectral estimates hold for each fixed $c$. By averaging over $Z$,
fix one $Z$ such that a fraction $1-o(1)$ of the labelings $c$ satisfy
\eqref{eq:gue} and~\eqref{eq:flat}. We can now work with a finite set of
matrices. On each orbit of $h$ under the changes $h_{ij}\mapsto h_{ij}+r_i-r_j$,
choose a representative and one maximizing line there. Extend by applying $D_r$. The
stabilizer of an edge array on the complete graph consists of global constant $r$,
whose diagonal unitary preserves every line. The assignment of lines is therefore
well defined, including when a maximizer is not unique. All these choices are made
before the rounding randomness.

\subsection{Rounding the phase}\label{sec:round}
A complex line determines phases only up to a common rotation. Rounding without
controlling that rotation could change many discrete coordinates when two lines are
close. We fix the rotation up to a $q$th root of unity before rounding the
coordinates.

Define $J_q(0)=0$ and $J_q(z)=|z|\exp(\mathrm i q\arg z)$ for $z\ne0$. This function
is invariant under multiplication by $\zeta$ and is $(1+2q)$-Lipschitz. To see the
latter, first match the moduli and then use $|u^q-v^q|\le q|u-v|$ for unit complex
numbers, with the smaller modulus as the common scale. For independent standard
complex Gaussians $\alpha_i$ of mean square one let
\[
                 H(w)=\sum_{i=1}^b\alpha_i J_q(w_i).
\]
Use these same $\alpha_i$ for every line. For a unit vector $w$, $H(w)$ is a
standard complex Gaussian. Moreover,
\begin{equation}\label{eq:rotate}
   H(D_r w)=H(w),\qquad H(e^{\mathrm i\theta}w)=e^{\mathrm i q\theta}H(w).
\end{equation}
Almost surely, on all the selected lines, $H(w)\ne0$. Rotate $w$ by any unit scalar
$\gamma(w)$ such that $\gamma(w)^q H(w)$ is positive real. By~\eqref{eq:rotate}, the
resulting vector $\widehat w=\gamma(w)w$ depends only on the line, up to a common
power of $\zeta$.

Independently choose angles $\theta_i$ uniform on $[0,2\pi)$. For nonzero
coordinates take $a_i(h)\in\Zq$ such that $\zeta^{a_i(h)}$ is nearest in angle to
$e^{\mathrm i\theta_i}\widehat w_i$. Ties occur with probability zero. The class of
$a$ modulo constants changes by $[r]$ on conjugating by $D_r$. For zero coordinates,
choose labels arbitrarily on the orbit representative and extend the \emph{entire
class} by adding $[r]$. This is consistent with the nonzero-coordinate rule and with
the stabilizer.

\begin{lemma}\label{lem:discrete}
Fix a $c$ satisfying \eqref{eq:gue}--\eqref{eq:flat}. With probability $1-o(1)$ over
the common rounding choices, all changes of at most $L$ entries of $c$ result in
center labels differing from the original ones on $o(b)$ centers after a
global shift. The shift may depend on the perturbation. The failure
probability is uniform over the stated spectral event.
\end{lemma}
\begin{proof}
There are at most $(1+qm)^L=\exp(O_q(L\log b))$ perturbations, including the
unchanged array. Align a maximizing vector for each perturbed matrix to the original
top eigenvector $v$, using Lemma~\ref{lem:robust}. The alignment for this argument
uses no rounding randomness. For every such aligned $w$,
\[
           \mathbb E_\alpha |H(w)-H(v)|^2
                    \le(1+2q)^2 b^{-1/5}.
\]
This difference is complex Gaussian, possibly zero. The probability that its modulus
exceeds $b^{-1/20}$ is at most $\exp(-b^{1/10}/(1+2q)^2)$. Since $L\log b=o(b^{1/10})$, a union bound over the perturbations
and $\Pr\{|H(v)|<b^{-1/100}\}\le b^{-1/50}$ give, with probability $1-o(1)$,
\[
          |H(v)|\ge b^{-1/100},\qquad
          |H(w)-H(v)|\le b^{-1/20}
                    \quad\text{for every }w.
\]
Consequently, for each $w$ one choice of its $q$-th root rotation yields
\begin{equation}\label{eq:rootclose}
                   \|\widehat w-\widehat v\|_2=O_q(b^{-1/25}).
\end{equation}
Indeed the argument of the ratio $H(w)/H(v)$ is $O(b^{-1/25})$. The remaining root
ambiguity changes all labels by the same element of $\Zq$.

Remove the $o(b)$ coordinates with $|v_i|<b^{-1/2-1/100}$. Also remove coordinates
for which the argument of $e^{\mathrm i\theta_i}\widehat v_i$ lies within $b^{-1/200}$
radians of a rounding boundary. The expected number of the latter is
$O_q(b^{1-1/200})$. Markov's inequality bounds their number by
$b^{1-1/400}$ with probability $1-o(1)$. This test is applied only to $v$.

For every $w$, \eqref{eq:rootclose} leaves at most $O_q(b^{1-1/25})$ coordinates
with $|\widehat w_i-\widehat v_i|>b^{-1/2-1/50}$. Away from all the exceptions both
entries are nonzero and their angles differ by $O(b^{-1/100})$, smaller than the
retained margin. Their discrete labels agree. The exceptional coordinates may depend
on $w$, but the count applies to all $w$ simultaneously. Comparing each to the same
reference proves the lemma.
\end{proof}

\begin{proof}[Proof of Lemma~\ref{lem:potential}]
For the fixed $Z$, Lemma~\ref{lem:discrete} implies that the expected fraction of
unsuccessful starting labelings is $o(1)$, counting every spectral failure as
unsuccessful. Fix one choice of the common rounding variables with at most this
fraction of failures. Put
\[
     s(c)=\bigl[\,\bigl(t(c)_{i,j}+a_i(h(c))\bigr)_{i,j\in[b]}\,\bigr].
\]
The shift $g_i^0$ of the rounded labels under~\eqref{eq:phasecross} cancels the
$-g_i^0$ from path integration, proving~\eqref{eq:equiv} on \emph{every} input. For
the successful starting labelings, changing at most $L$ edges affects $t$ on at most
$L$ paths, and the rounded labels on $o(b)$ paths modulo a constant. The total is
$o(n)$ vertices, hence at most $n/20$ for large $b$. This proves \eqref{eq:good}.
\end{proof}

\section{Verification}\label{sec:formal}

We formalized the unit-charge case of Theorem~\ref{thm:main} in
Lean~4~\cite{lean} using mathlib~\cite{mathlib}. For $b\ge10^{6000}$,
the theorem \texttt{ModTree.quantitative} gives the explicit bound
\[
        b < \bigl(48(p-1)(\lfloor\log_2 S\rfloor+2)\bigr)^{100d}.
\]
The input is a list of formula trees with the size and depth conventions
of Section~\ref{sec:syntax}. The theorem \texttt{ModTree.for\_every\_prime}
chooses $q$ independently of the depth. The formal proof derives a
sufficient spectral gap by Gaussian integration by parts for resolvents
and uses discrete rounding. It proves the stated bound without assuming
the spectral limit used in Section~\ref{sec:line}.
\ifx\proofrepo\empty\else
The \href{\proofrepo}{proof repository} includes reproduction instructions.
\fi

\paragraph{Use of AI tools.}
OpenAI Codex was used to assist in proving several auxiliary lemmas, performing
formal verification, and editing parts of the manuscript for clarity and readability.
All proofs, formalizations, and text were thoroughly reviewed by the authors, 
who take full responsibility for the content.

\appendix
\section{Checking the inference rules}\label{sec:rules}

\begin{proof}[Proof of Lemma~\ref{lem:rules}]
We use induction on the list of lines. All equalities denoted by
$\simeq$ are tested on the same vector $\xi$.
For $C=\bigvee_i A_i$, put $b_i=B_{A_i}$. The two statements we need
from~\eqref{eq:logic} are
\begin{equation}\label{eq:kill}
   (1-B_C)b_i\simeq0,\qquad
   \bigl(Rb_i\simeq0\text{ for all }i\bigr)\ \Longrightarrow\
                    RB_C\simeq0.
\end{equation}
For the implication, multiply each premise by $V_i$ and add.
It suffices that $\deg R+2a\le D$, independently of the number
of children.

\subsec{Small connectives and initial clauses.}
For $s\le3$ let $P=\prod_{i=1}^s(1-b_i)$. The first part
of~\eqref{eq:kill} gives $(1-B_C)P\simeq1-B_C$ by removing one
factor at a time. Since $b_i(1-b_i)\simeq0$, we also have $Pb_i\simeq0$
for each $i$. The implication gives $PB_C\simeq0$. Consequently
\begin{equation}\label{eq:smallor}
                          1-B_C\simeq P.
\end{equation}
Repeated children give the same expression on $\xi$ by idempotence.
By duality, binary conjunction acts by multiplication. For an input
clause $P$ is its violation polynomial and vanishes on $U$. For
excluded middle the product is $B_A(1-B_A)$, also zero on $\xi$.
Both types of lines therefore have value one.

\subsec{Weakening and cut.}
For $A\lor B$, its complement kills $B_A$, which has value one by
induction. For the set form of weakening the complement of the enlarged
disjunction kills all children of the premise, so it kills the premise
itself. In either case the complement vanishes. For cut, the calculation
following Lemma~\ref{lem:rules} applies with the two premise equalities
given by induction.

\subsec{Merging and unmerging.}
Let $G=\bigvee\Gamma$, $H=\bigvee(\{G\}\cup\Delta)$ and
$J=\bigvee(\Gamma\cup\Delta)$. The polynomial $1-B_J$ kills the
approximants of every child in $\Gamma$ and $\Delta$, hence $B_G$
and then $B_H$. Conversely $1-B_H$ kills $B_G$ and every child in
$\Delta$. For $A\in\Gamma$, multiply $(1-B_H)B_G\simeq0$ by $B_A$
and use $B_GB_A\simeq B_A$. Thus $1-B_H$ kills all children of $J$ and
hence $B_J$. The two equalities give $B_H\simeq B_J$.

\subsec{Modular axioms.}
The empty tests have the prescribed values. For~\eqref{eq:mod}
let $H=\sum_{A\in\mathcal A} B_A$, counting multiplicities, and
$u=B_B$. The approximants of $X,Y,Z$ are respectively
\[
    1-(H-j)^{p-1},\qquad 1-(H+u-j)^{p-1},\qquad
    1-(H-j+1)^{p-1}.
\]
On every Boolean input, $u$ is zero or one. In the first case $Y$
agrees with $X$ and in the second with $Z$. The polynomials therefore
satisfy the recurrence and all four clauses~\eqref{eq:four} on the
Boolean cube when the outer connectives are evaluated exactly.
Replacing each of those connectives using~\eqref{eq:smallor} gives
the same values on $\xi$.

\subsec{Degree bound.}
Equation~\eqref{eq:smallor} costs at most $5a$, including the factor
$V_i$ in~\eqref{eq:kill}. In the structural rules all multipliers $R$
in~\eqref{eq:kill} have degree at most $2a$. For the recurrence,
treat $X,Y,Z,B$ as inputs. After expanding the equivalence there are
ten input occurrences. Each replacement of an outer connective by its
exact polynomial can be made in a context of degree at most $10a$ in
the original variables. Indeed, the context is affine in the occurrence
being replaced, and each other leaf contributes degree at most $a$.
Thus $15a$ suffices for each replacement and the final Boolean identity.
An earlier line is used only through its equality on $\xi$, so these
bounds apply afresh at each inference. They are within~\eqref{eq:budget}.
\end{proof}

\section{A direct Gaussian estimate}\label{sec:elementary}
The main argument uses the edge limit of the GUE to simplify the choice of
exponents. For the exponent in Theorem~\ref{thm:main}, one can instead prove a
weaker gap estimate directly. We include this version so the spectral condition can
be checked independently of the limiting point process.

\begin{prop}\label{prop:direct}
For the normalized complex Hermitian Gaussian matrix of Section~\ref{sec:geometry},
\[
     \Pr\big\{\lambda_1\ge1,\ \|A\|_{\rm op}\le4,\
                       \lambda_1-\lambda_2\ge b^{-0.77}\big\}=1-o(1).
\]
This suffices for Lemma~\ref{lem:robust} with the same $b^{-1/10}$ bound.
\end{prop}

\begin{proof}
We compare the inverse gap at the top with the sum of all inverse gaps from the top
eigenvalue. The leading terms of the upper and lower estimates for this sum cancel.

\subsec{A deterministic comparison.}
Put $\eta=b^{-0.48}$. By unitary tridiagonalization the eigenvalues have a coupling
to the eigenvalues $\mu_i$ of a zero-diagonal real symmetric tridiagonal matrix $J$
with successive off-diagonal entries $\sqrt{j/b}$, $j=1,\ldots,b-1$, such that
\begin{equation}\label{eq:couple}
             \max_i|\lambda_i-\mu_i|\le \eta
\end{equation}
except on an event of probability smaller than any inverse polynomial. Here the
$\mu_i$ are in decreasing order.

To recall the construction~\cite[Corollary 2.3]{de}, expose the first column and
rotate its tail onto the first coordinate of the remaining block. The remaining
Hermitian block is independent of the column and invariant under the chosen unitary
rotation. Repeat within this block. In reverse order the new diagonal entries are
real Gaussians of variance $1/b$, and the subdiagonal entries have law
$\sqrt{Y_j/b}$ for $Y_j$ a sum of $j$ independent mean-one exponential variables.
The exponential moment bound gives
\[
                   \Pr\{|\sqrt{Y_j}-\sqrt j|>t\}\le2e^{-t^2}.
\]
Indeed the Chernoff exponent at $ju^2$ is $j(u^2-1-2\log u)\ge j(u-1)^2$ for $u>0$,
using the appropriate tail. Take $t=\eta\sqrt b/3$ and use the Gaussian tail bound
on the diagonal. The absolute row sums of the difference are at most $\eta$ except
on the stated event. The eigenvalue variational principle proves~\eqref{eq:couple}.
The subdiagonal entries are positive almost surely, so the tridiagonal
eigenvector recurrence gives a simple spectrum.

The norm of $J$ is at most two. A unit vector constant on the last $\lfloor
b/4\rfloor$ positions and zero elsewhere has Rayleigh quotient greater than $3/2$
for large $b$. This proves the two spectral bounds other than the gap. It also
yields $\mathbb E\lambda_1\le2+O(\eta)$, using $\mathbb E\operatorname{tr}(A^2)=b$
and Cauchy--Schwarz on the exceptional event.

\subsec{The inverse gaps away from the second eigenvalue.}
Let $p_j$ be the monic characteristic polynomial of the leading $j$ by $j$ part of
$J$. Then $p_0=1,p_1=z$ and
\[
        p_j=z p_{j-1}-\frac{j-1}{b}p_{j-2},\qquad p'_j=j p_{j-1}.
\]
The derivative formula follows by induction in the recurrence. Thus $p_b''-b z
p_b'+b^2p_b=0$. Write
\[
             m(z)=\frac{p_b'(z)}{b p_b(z)}
                      =\frac1b\sum_i\frac1{z-\mu_i}\qquad (z>2).
\]
We have $m^2-zm+1=-m'/b$ and $-m'\le m/(z-2)$. At $z=2+2\eta$,
\[
             (m-1)^2\le (2\eta+1/(2b\eta))m,
                    \qquad m\ge1-O(\sqrt\eta).
\]
On the event \eqref{eq:couple}, $\lambda_1-\lambda_i\le 2+2\eta-\mu_i$, so
\[
   \sum_{i\ge3}(\lambda_1-\lambda_i)^{-1}
                         \ge b\,m(2+2\eta)-1/\eta
                         \ge b-O(b^{0.76}).
\]
This lower bound holds in expectation as well, using nonnegativity on the exceptional event.

\subsec{An upper estimate on the sum of all inverse gaps.}
In the real space of Hermitian matrices take a Hilbert--Schmidt orthonormal basis
$H_a$. In $A=\sum_a x_a H_a$ the $x_a$ are independent $N(0,1/b)$. The function
$f(x)=\lambda_1(A)$ is convex, positively homogeneous and Lipschitz. At a simple
spectrum, with an orthonormal eigenbasis $(v_i)$, differentiating the eigenvalue
equation along $H_a$ gives
\[
    \partial_a f=v_1^* H_a v_1,\qquad
    \partial_a^2 f=2\sum_{i\ge2}
                  \frac{|v_i^*H_a v_1|^2}{\lambda_1-\lambda_i}.
\]
Indeed the component of the derivative of $v_1$ along $v_i$ is
$v_i^*H_a v_1/(\lambda_1-\lambda_i)$, and the parallel component contributes zero to
the real derivative of $\partial_a f$. For $i\ne1$, $\sum_a |v_i^*H_a v_1|^2=1$, as
one sees using the real symmetric and imaginary skew basis elements in the
eigenbasis.

By one-dimensional Gaussian integration, $\mathbb E\partial_a^2 f\le b\mathbb
E(x_a\partial_a f)$. For a justification without an integrability assumption on the
second derivative, take the nonnegative symmetric second difference divided by $t^2$
in coordinate $a$. Fatou's lemma bounds the expectation of the second derivative by
the lower limit of these expectations. Moving both translations onto the Gaussian
density gives the integral of $f$ against the second derivative of that density as
$t\to0$. Domination follows from at most linear growth and Gaussian tails. One
integration by parts is valid since $f$ is Lipschitz, and gives the stated right
side.

Sum over $a$ and use $\sum_a x_a\partial_a f=f$ almost surely to obtain
\[
        \mathbb E\sum_{i\ge2}(\lambda_1-\lambda_i)^{-1}
                       \le \tfrac b2\mathbb E\lambda_1
                       \le b+O(b\eta).
\]
Subtracting the lower estimate for $i\ge3$ gives
$\mathbb E(\lambda_1-\lambda_2)^{-1}=O(b^{0.76})$.
Markov's inequality proves the proposition. With this gap the squared distance
estimate in Lemma~\ref{lem:robust} is $O(b^{-0.22}(\log b)^2)$, which still
suffices.
\end{proof}

\end{document}